\documentclass[conference]{IEEEtran}
\IEEEoverridecommandlockouts
\usepackage{cite}
\usepackage{amsmath,amssymb,amsfonts}
\usepackage{amsthm}
\usepackage{array}
\usepackage{algorithmic}
\usepackage{graphicx}
\usepackage{textcomp}
\usepackage[table]{xcolor}
\usepackage{tikz} 
\def\BibTeX{{\rm B\kern-.05em{\sc i\kern-.025em b}\kern-.08em
    T\kern-.1667em\lower.7ex\hbox{E}\kern-.125emX}}

\usepackage{url}

\DeclareMathAlphabet{\mathcal}{OMS}{cmsy}{m}{n} 
\usepackage{siunitx}
\usepackage{import} 
\usepackage{booktabs}
\usepackage{multirow}
\usepackage{multicol}

\definecolor{lightgreen}{RGB}{204,224,254}
\definecolor{lightred}{RGB}{254,223,186}
\definecolor{lightgray}{RGB}{230,230,230}

\newtheorem{proposition}{Proposition}

\usepackage{bm}
\usepackage{hyperref}
\DeclareMathAlphabet{\mathsfit}{\encodingdefault}{\sfdefault}{m}{sl}
\SetMathAlphabet{\mathsfit}{bold}{\encodingdefault}{\sfdefault}{bx}{n}

\def\gL{{\mathcal{L}}}
\def\gM{{\mathcal{M}}}

\newcommand{\MoHe}[1]{\textcolor{blue}{#1}}

\newif\ifshowold\showoldfalse

\newcommand\copyrighttext{%
	\footnotesize \textcopyright 2026 IEEE. Personal use of this material is permitted. Permission from IEEE must be obtained for all other uses, in any current or future media, including reprinting/republishing this material for advertising or promotional purposes, creating new collective works, for resale or redistribution to servers or lists, or reuse of any copyrighted component of this work in other works.
}
\newcommand\copyrightnotice{%
	\begin{tikzpicture}[remember picture,overlay]
		\node[anchor=south,yshift=10pt] at (current page.south) {\fbox{\parbox{\dimexpr\textwidth-\fboxsep-\fboxrule\relax}{\copyrighttext}}};
	\end{tikzpicture}%
}

\begin{document}

\title{Stochastic selection and memory-aware decomposition for optimization-based workflow placement in serverless computing}

\author{\IEEEauthorblockN{Moritz Heinlein}
\IEEEauthorblockA{\textit{Process Automation Systems} \\
\textit{TU Dortmund University}\\
Dortmund, Germany \\
https://orcid.org/0000-0002-2476-5919}
\and
\IEEEauthorblockN{Joshua Adamek}
\IEEEauthorblockA{\textit{Process Automation Systems} \\
\textit{TU Dortmund University}\\
Dortmund, Germany \\
https://orcid.org/0009-0004-5948-6903}
\and
\IEEEauthorblockN{Natalie Carl}
\IEEEauthorblockA{\textit{Scalable Software Systems} \\
\textit{Technische Universität Berlin}\\
Berlin, Germany \\
https://orcid.org/0009-0000-5991-9255}
\and
\IEEEauthorblockN{Trever Schirmer}
\IEEEauthorblockA{\textit{Scalable Software Systems} \\
\textit{Technische Universität Berlin}\\
Berlin, Germany \\
https://orcid.org/0000-0001-9277-3032}
\and
\IEEEauthorblockN{David Bermbach}
\IEEEauthorblockA{\textit{Scalable Software Systems} \\
\textit{Technische Universität Berlin}\\
Berlin, Germany \\
https://orcid.org/0000-0002-7524-3256}
\and
\IEEEauthorblockN{Sergio Lucia}
\IEEEauthorblockA{\textit{Process Automation Systems} \\
\textit{TU Dortmund University}\\
Dortmund, Germany \\
https://orcid.org/0000-0002-3347-5593}
}

\maketitle
\copyrightnotice %

\begin{abstract}
Serverless edge computing has become a powerful cloud framework for executing large workflows, since it removes the need for users to manage the underlying servers and edge devices.
One fundamental challenge is the deployment of these workflows on a large number of different servers and edge devices. Previous work has addressed this 
issue by modeling workflows and devices such that this optimal placement problem is decomposed into regional structures of the serverless architecture, allowing for a scalable solution strategy. Another challenge toward real-world applicability of these approaches is the static workflow selection strategy during the online scheduling, leading to blocking of function executions due to resource constraints. 
To overcome this challenge, we propose in this work a randomized routing policy that is incorporated in the placement problem and allows for flexible real time scheduling of the deployment of individual workflows on the serverless architecture. To further reduce waiting time during runtime, blocking mechanisms stemming from the decomposition are handled through additional memory aware constraints and normalizations. A 20 percent reduction in waiting time and a vanishing gap with respect to the centralized solution are shown in a simulated scheduling case study. Further improvements result from the combination with state-aware selection rules.
\end{abstract}


\section{Introduction}
\label{sec:introduction}
Serverless computing has become an attractive paradigm for Internet-of-Things applications~\cite{rajan_review_2020}, as the entire orchestration of resources and execution of computational demand lies with the provider, enabling flexible and simple usage. Function-as-a-service (FaaS) platforms~\cite{yilmaz_multivocal_2020} offer these services, by handling the deployment and execution of specific functions, provided together with their data and software dependencies~\cite{eismann_state_2022}, on the actual physical devices in the cloud. Recently, the deployment of workflows, containing many functions executed in series or in parallel, has become the focus of FaaS research~\cite{mahgoub2021sonic,wang2024briskchain}.

We distinguish between the deployment phase, commonly referred to as the \emph{placement problem}, where each function of the workflow is assigned to a physical device in the serverless architecture and the selection phase where one of the workflows is dynamically assigned to a specific user request~\cite{xie_workflow_2023}.  
In this work, we focus on the optimal placement problem, where the deployment is optimized considering latencies, evaluation time, monetary costs or energy demand~\cite{GHORBIAN2024103291}. 
In~\cite{GHORBIAN2024103291}, existing placement approaches are classified into machine-learning based \cite{raza2023configuration}, heuristic-based \cite{DEHURY2024111179} and model-based methods \cite{costless,neptune,luo2024efficient,MOAKHAR2024103890,zahed2025efficient}.
Heuristic approaches trade optimality for scalability to large workflow and cloud infrastructures~\cite{GHORBIAN2024103291}. Thus, they have been widely adopted in practical serverless platforms such as XFaaS \cite{sahraei_xfaas_2023} and ECO \cite{alarbi2024eco}. 
Model-based methods instead state the placement as an optimization problem over an explicit model of the workflow and of the infrastructure. The workflow is usually a directed acyclic graph~\cite{majewski} and the infrastructure a network of nodes~\cite{xu2023stateful}.
This paper extends the model-based framework of~\cite{adamek_large_scale}, which formulates a mixed-integer nonlinear program (MINLP) for the placement problem addressing two fundamental challenges in the placement problem. 
First,~\cite{adamek_large_scale} addresses the problem of rising serverless architecture sizes and the addition of edge and fog devices by providing a decentralized regional decomposition approach to efficiently solve the optimization problem for a larger number of nodes.
Second, many costs such as monetary costs and evaluation time are dependent on the actual user request sequence and the selection of a deployment of a workflow during runtime. Thus, the placement problem, which can only be solved during the deployment phase, is dependent on the stochastic selection process of requests during runtime, especially if blocking of resources should be considered. Hard constraints for resources are difficult to establish, as the stochastic realizations of request sequences cannot be anticipated during the deployment phase. 
To address this challenge, the authors of~\cite{adamek_large_scale} incorporate a fixed selection policy for user requests and a heuristic utilization cost to reduce the waiting time introduced through resource blocking into the decomposition.
While these serve as a first step toward solving the two-stage optimization problem, the heuristic nature of the utilization cost as well as the fixed selection policy during scheduling lead to avoidably high waiting times due to resource blocking.

This paper addresses the conservatism of the approach with regard to the fixed selection policy and the heuristic utilization penalty with the following three contributions: First, we relax the selection variable to a routing probability, which enables the consideration of multiple selection options for each user. For the decomposition, this allows to replace regional uniformity with a demand conservation constraint between the levels. Second, we improve the memory awareness of the formulation by adding an eligibility constraint that forbids the placement on devices with not enough memory and by deriving the smallest utilization penalty the lower level can incur to ensure consistency of the utilization penalty over all levels.
Finally, we investigate recourse in dynamic scheduling, where scheduling takes the current system state into account, to potentially further reduce blocking and therefore waiting time.
Simulated case studies on synthetic workflows and real request traces compare these extensions with the previous approach, as well as heuristic placement and show a significant reduction in waiting time.

The remainder of the paper is organized as follows. Section~\ref{sec:method} summarizes the placement MINLP formulation and its decomposition, Section~\ref{sec:improvements} develops the two extensions and states the resulting optimization problem, Section~\ref{sec:results} reports the case studies and Section~\ref{sec:conclusion} concludes.

\section{Optimization-based workflow placement}
\label{sec:method}
This section summarizes the placement problem and the decomposition of~\cite{adamek_large_scale}, such that it can be extended in Section~\ref{sec:improvements}.
\subsection{Serverless infrastructure modeling}
\label{sub:serverless_modeling}
We consider a hierarchical edge-fog-cloud architecture instead of a fully connected peer-to-peer infrastructure. It contains every compute node that may host a workflow function, namely edge nodes close to the users, optional fog or regional nodes and cloud nodes operated by one or several providers. A user device is both an origin of requests and a placement candidate, because it contributes its own compute resources. 
Latency, runtime factor, cost and resource attributes model the differences between providers, regions and node types.

The placement problem assigns each function $m$ of every workflow deployment $n$ to a node $i \in \{0,\ldots,n_{\text{nodes}}-1\}$ of this structure. Cloud nodes provide higher computational power and reduce the computation time of a function. However, executing a function on them incurs monetary cost, whereas computation on edge nodes is assumed to be free. The formulation is not restricted to this assumption. Each cloud node $i$ belongs to an entity, for instance a company or a provider, that defines a constant price $p_{\text{RAM},i}$ to execute one megabyte for one second, a price $p_{\text{send},i}$ per megabyte of data sent or received and a price $p_{\text{data},i}$ per megabyte of dependency data transferred for a function execution.

Nodes within the same region communicate over local links, whereas communication between two regions is routed through their head nodes, which may be physical gateways, provider endpoints or logical aggregation points of the orchestration layer. 
The architecture is therefore not fully connected at the physical level.
This structure induces a hierarchy of levels $l \in \{0,\ldots,n_l-1\}$. At each level $l$ we consider $n_{\text{regions},l}$ regions or providers indexed by $r$, each containing $n_{\text{nodes},l,r}$ nodes indexed by $i$, so that the number of regions at level $l$ equals the number of nodes at level $l-1$,
$ n_{\text{regions},l}=\sum_{r=0}^{n_{\text{regions},l-1}-1}n_{\text{nodes},l-1,r} .$
The head node of a region is indexed by $i=0$.
Latencies are defined for every connection between two nodes of the same region, where $L_{l,r,i,j}$ denotes the latency between nodes $i$ and $j$ in region $r$ at level $l$, abbreviated by $L_{i,j}$ when only one region is considered. The latency between two nodes of different regions is computed by ascending the hierarchy and summing the latencies to the respective head nodes in each level until both belong to a common region.
To navigate the hierarchy we use two index maps.  
For a region $r$ at level $l$, $\text{succ\_node}(l,r)$ and $\text{succ\_region}(l,r)$ return the node at level $l-1$ that represents this region and the region that node belongs to.
\subsection{Operation modeling}
The serverless platform is responsible for resource management, orchestration, deployment, and instance selection, while providing a unified orchestration layer across multiple cloud providers and edge/fog regions. When a user initiates the deployment of one or more workflows, the orchestration layer determines the nodes on which the corresponding functions should be placed. 
For each workflow, a placement problem is formulated and solved jointly across all of its deployments.
In the centralized setting, a single entity with access to the complete infrastructure model solves it once. Under decomposition, regional head nodes solve local subproblems. Once the system is operational, users invoke workflows through requests generated at leaf nodes. For every incoming request, the platform employs a selection policy to determine which of the available deployed instances should handle the request. After the initial placement has been established, no subsequent rescheduling is considered.
\subsection{Workflow modeling}
\begin{figure}[tbp]
	\centering
	\includegraphics[width=0.49\textwidth]{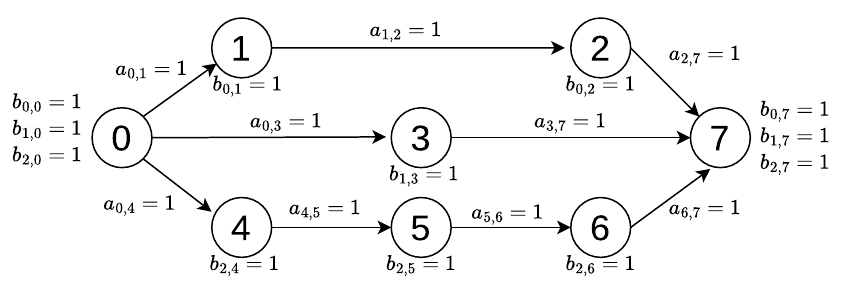}
	\caption{Workflow with eight functions and three branches,  $b_{c,m}=1$ places function~$m$ in branch~$c$, $a_{m,\tilde{m}}=1$ connects functions~$\tilde{m}$ and $m$, adapted from~\cite{adamek_large_scale}.}
	\label{fig:workflow}
\end{figure}

Workflows are commonly modeled as directed acyclic graphs~\cite{costless,wang}. A workflow consists of $n_{\text{func}}$ functions and is deployed $n_{\text{deployments}}$ times. Functions are stateless~\cite{eismann_state_2022}, so all inputs and data dependencies are provided externally and each function runs once whenever the workflow is invoked. Up to $n_{\text{branches}}$ parallel branches are allowed, where $b_{c,m}=1$ indicates that function $m$ belongs to branch $c$ and $a_{m,\tilde m}=1$ indicates that function $\tilde m$ succeeds function $m$ and thus that data are transferred between the two. Figure~\ref{fig:workflow} illustrates an exemplary workflow structure.

Each function is characterized by its memory usage $\text{RAM}_m$ and its computation time $t_{\text{func},m}$ on a reference device. Upon completion, a function $m$ sends data $d_{\text{send},m}$ to its successor within its branch, the first function of a workflow receives the input data $d_{\text{in}}$ from the invoking user and a function $m$ may require dependency data $d_{\text{data},m}$ that reside physically on nodes of the architecture. Table~\ref{tab:parameters} summarizes the notation.

\begin{table}[tbp]
\centering
\caption{Model parameters and variables of the placement problems~\eqref{eq:main} and~\eqref{eq:main_new}.}
\label{tab:parameters}
\footnotesize
\setlength{\tabcolsep}{3pt}
\begin{tabular}{@{}>{\raggedright\arraybackslash}p{0.17\columnwidth} >{\raggedright\arraybackslash}p{0.77\columnwidth}@{}}
\hline
Notation&Definition\\
\hline
$k$&Index of a leaf\\
$i$, $j$&Indices of nodes\\
$l,r$&Index of a level and region within a level\\
$m$, $\tilde m$&Indices of functions\\
$c,n$&Index of a branch and deployment of the workflow\\
$H_{k,n}$&Variable selecting deployment $n$ for a request from leaf $k$\\
$P_{n,m,i}$&Variable placing function $m$ of deployment $n$ on node $i$\\
$C_{m,i}$&Cost to execute function $m$ on node $i$\\
$D_{m,i,j}$&Cost to send the data generated by $m$ from node $i$ to $j$\\
$T_{n}$&Time to execute deployment $n$\\
$t_{m,i}$&Time to execute function $m$ on node $i$\\
$L_{l,r,i,j}$&Latency between nodes $i$ and $j$ of region $r$ in level $l$\\
$p_{\text{RAM},i}$&Cost to execute one MB of RAM for one second on node $i$\\
$p_{\text{send},i}$&Cost to send one MB of output data from node $i$\\
$p_{\text{data},i}$&Cost to transfer one MB of dependency data on node $i$\\
$d_{\text{data},m}$&Dependency data of a function $m$\\
$d_{\text{send},m}$&Output data of a function $m$\\
$d_{\text{in}}$&Input data of a workflow\\
$t_{\text{func},m}$&Running time of $m$ on a reference device\\
$\text{RAM}_m$&Memory usage of function $m$\\
$R_{\text{func},m,i}$&Memory occupancy of $m$ on node $i$\\
$x_{m,i}$&Runtime factor of function $m$ on node $i$\\
$b_{c,m}$&Indicates that function $m$ belongs to branch $c$\\
$a_{m,\tilde m}$&Indicates that $\tilde m$ succeeds function $m$\\
$\lambda_k$&Request rate of leaf $k$\\
$\nu_{l,r}$&Rate of the requests reaching region $r$ from outside\\
$\text{RAM}_{\text{max},i}$&Memory capacity attributed to node $i$\\
$M_i$&Utilization of node $i$\\
$u_{n,m}$&Utilization of function $m$ of deployment $n$\\
$n_{l}$&Number of levels\\
$n_{\text{regions},l}$&Number of regions in level $l$\\
$n_{\text{nodes},l,r}$&Number of nodes in region $r$ of level $l$\\
$n_{\text{func}}$&Number of functions of the workflow\\
$n_{\text{branches}}$&Number of branches of the workflow\\
$n_{\text{deployments}}$&Number of deployments of the workflow\\
$\mathcal{M}_n$&Functions of deployment $n$ placed outside the region\\
$M^0_{i}$&Utilization of node $i$ left by earlier workflows\\
$\Gamma(\cdot)$&Step function\\
\hline
\multicolumn{2}{@{}l}{Introduced in Section~\ref{sec:improvements}}\\
$\lambda^{\text{own}}_{l,r,k}$&Rate of the requests originating at leaf $k$\\
$\lambda^{\text{ext}}_{l,r,n}$&Rate of the requests from outside region $r$ routed to $n$\\
$\mathcal{L}(i)$&Physical devices represented by node $i$\\
$c_j$&Memory capacity of device $j$\\
$\text{RAM}^{\text{node}}_i$&Largest device capacity within node $i$\\
$\text{Cap}_i(x)$&Norm of the capacities of node $i$ able to host $x$\\
\hline
\end{tabular}
\end{table}

\subsection{Decision variables and problem structure}
Linear mixed-integer formulations of the placement problem exist~\cite{jia,luo2024efficient}. However, the formulation considered here captures parallel workflow branches, data dependencies and communication costs, which requires a mixed-integer nonlinear program. Since each workflow is placed separately, its index is omitted for brevity.

Each function $m$ of deployment $n$ has to be placed on exactly one node, which is expressed by the binary variable $P_{n,m,i}$ and the constraint $\sum_iP_{n,m,i}=1$. The main difficulty in stating the cost is that the cost of a placement can be evaluated only once the selection behavior is known. The corresponding variable $H_{k,n}$ is generally not known at deployment time. Modeling it exactly leads to a two-stage stochastic program~\cite{schultz_twostage_1996} in which the placement would have to be optimized over all realizations of $H_{k,n}$, which is prohibitive for large architectures.

The formulation therefore assumes a deterministic selection policy that is fixed before operation and treated as a decision variable of the placement problem,
\begin{align}
\label{eq:det_H}
	H_{k,n}\in\{0,1\}\, ,\qquad\sum_{n}H_{k,n}=1\qquad\forall k\, .
\end{align}
Such a policy cannot adapt to the stochastic nature of the user requests, so no recourse is possible. This may lead to an accumulation of blocked resources or deployed functions and thus amplifies the need to address blocking within the placement problem. Section~\ref{sec:improvements} relaxes~\eqref{eq:det_H}.

\subsection{Problem definition}
\label{sub:problem_statement}
Two competing objectives influence the placement, the time required to evaluate a workflow and the monetary cost incurred by the user who invokes it.

The execution time of a deployment is determined by its slowest branch, expressed by an auxiliary variable $T_n$ with $T_n\ge T_{n,c}$ for all branches $c$. The time of branch $c$ sums the execution times of its functions and the latencies between the nodes hosting consecutive functions,
\begin{align*}
	T_{n,c} = \sum_{m}\sum_{i}\Big(&b_{c,m}P_{n,m,i}t_{m,i}\\[-2pt]
	&+ \sum_{\tilde m}\sum_{j}P_{n,m,i}P_{n,\tilde m,j}a_{m,\tilde m}b_{c,m}L_{i,j}\Big)\, ,
\end{align*}
where $t_{m,i}=x_{m,i}t_{\text{func},m}$ is the execution time of function $m$ on node $i$ and $x_{m,i}$ the runtime factor of that node, which is smaller than one on the faster cloud nodes. The latency term introduces bilinear products of placement variables.

A function occupies the memory of the node that executes it for exactly that duration, so its memory occupancy on node $i$ is
$	R_{\text{func},m,i}=\text{RAM}_mt_{m,i}.$
The monetary cost consists of a linear part, the execution cost
\begin{align*}
	C_{m,i}= p_{\text{RAM},i}\text{RAM}_m t_{\text{func},m}+p_{\text{data},i}d_{\text{data},m}
\end{align*}
of function $m$ on node $i$, where $p_{\text{data},i}=0$ if the dependency data are already available on node $i$. Execution cost is based on the reference duration $t_{\text{func},m}$, so that a faster node is not also cheaper per invocation. The second part is bilinear and describes the transfer of data between adjacent functions on different nodes, with
\begin{align*}
	D_{m,i,j}&= (p_{\text{send},i}+p_{\text{send},j})d_{\text{send},m}\, ,\\
	S_{n,m,i}&=\sum_{\tilde m}\sum_{j} P_{n,m,i}P_{n,\tilde m,j}a_{m,\tilde m} D_{m,i,j}\, .
\end{align*}
In addition, the communication between a user and the nodes executing the first and the last function of a deployment contributes to both cost terms. All costs are incurred by user requests, which arrive at every leaf $k$ with rate $\lambda_k$, so each contribution is weighted by $\lambda_k$ to obtain the expected cost rate.

Waiting time due to blocking is not included in the above costs. Since the sequence of requests cannot be anticipated, hard constraints on the usage of a node or a deployed function would lead to conservative placements. Modeling the waiting time itself is equally intractable at deployment time, so a third cost term penalizes the expected utilization of the resources whose exhaustion causes blocking. A node $i$ blocks further executions once its memory capacity $\text{RAM}_{\text{max},i}$ is exhausted, which motivates the node utilization
\begin{align} \label{eq:RAM_utilization_OG}
	M_i=\frac{\sum_k\sum_n\sum_m \lambda_k H_{k,n} P_{n,m,i}R_{\text{func},m,i}}{\text{RAM}_{\text{max},i}}+M^0_{i}\, ,
\end{align}
where $M^0_{i}$ accumulates the utilization caused by previously placed workflows. A deployed function blocks if it is already serving another request motivating the function utilization
\begin{align} \label{eq:function_utilization_OG}
	u_{n,m}=\sum_{k}\sum_{i}\lambda_kH_{k,n}P_{n,m,i}t_{m,i}\, .
\end{align}
Both quantities are dimensionless and are penalized quadratically, as a surrogate for the cost of the waiting time that congestion of the respective resource causes.

The utilization penalty forms with the two cost components a multi-objective problem, treated by a weighted sum~\cite{marler_weighted_2010} with weights chosen such that the objective is dimensionless, $w_1[\$^{-1}]$, $w_2[\mathrm{s}^{-1}]$ and $w_3[-]$. The placement problem reads
\begin{align}
\label{eq:main}
	\underset{P,T,H,S}{\operatorname{min}}\ \ &w_1Z+w_2B+w_3U\, ,\\
	Z=\sum_{k}\sum_{n}\lambda_kH_{k,n}\Big(&\sum_{i}\sum_{m}(P_{n,m,i}C_{m,i}+S_{n,m,i})\notag\\[-2pt]
	&+\sum_{i}P_{n,m_{\text{start}},i}D_{\text{in},i}\notag\\[-2pt]
	&+\sum_{i}P_{n,m_{\text{end}},i}D_{m_{\text{end}},i,k}\Big)\, ,\notag\\
	B=\sum_{k}\sum_{n}\lambda_kH_{k,n}\Big(&T_{n}+\sum_{i}\big(P_{n,m_{\text{start}},i}+P_{n,m_{\text{end}},i}\big)L_{k,i}\Big)\, ,\notag\\
	U=\sum_{n}\sum_{m}&(u_{n,m})^2+\sum_{i}M_i^2\, ,\notag
\end{align}
subject to the constraints stated above. Every cost is nonlinear because selection and placement variables are multiplied. Further nonlinear terms arise in the constraints from the interaction of adjacent functions on different nodes. The problem is therefore a mixed-integer nonlinear program whose solution time grows exponentially with the number of nodes, which motivates the decomposition shown in the following subsection. Its complete statement, including the modifications introduced in this work, is given in~\eqref{eq:main_new}.

\subsection{Decomposition strategy}
\label{sub:decomposition}
\begin{figure}[tbp]
 \centering
 \includegraphics[width=0.48\textwidth]{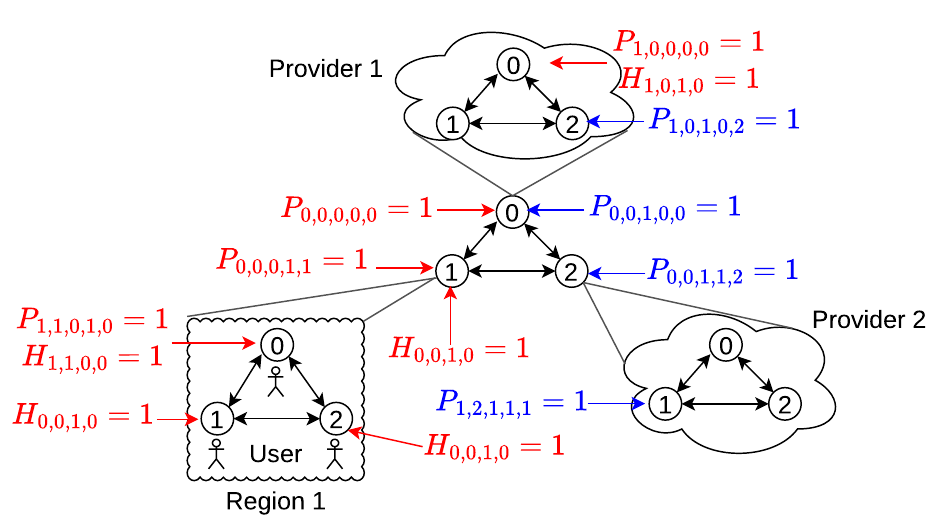}
 \caption{Decomposed placement of one workflow deployed twice on three edge nodes and two providers with three devices each. Each region is represented by a single node of the level above, which determines $P$ and $H$ and whose placements are resolved in the subproblem of that region. Selection is performed once per region, so a deterministic policy serves all three edge nodes with the same deployment, adapted from~\cite{adamek_large_scale}.}
 \label{fig:example_decomposed}
\end{figure}

Solving~\eqref{eq:main} centrally is impractical for two reasons. First, it requires complete knowledge of all costs, runtime factors and latencies of the entire architecture on a single node, which is unrealistic across providers. Second, the solution time of~\eqref{eq:main} grows exponentially with the number of nodes. Since the architecture is not fully connected, it is natural to divide it into regions represented by a single node at the next higher level and to extend this idea to the optimization problem itself. On every level the placement within a region is decided by its head node, which holds the local latencies, costs and runtime factor. Regions are chosen such that node characteristics remain homogeneous and edge nodes are grouped only with other edge nodes. The decision variables become $H_{l,r,k,n}$ and $P_{l,r,n,m,i}$ for the $r$ subproblems of level $l$, which are solved level by level from the top and, within a level in parallel. Figure~\ref{fig:example_decomposed} illustrates the structure of a decomposed architecture with the subproblem solutions.

Four additional constraints couple the levels. For readability we write $\hat k=\text{succ\_node}(l,r)$ for the upper-level representative of region $r$ and $\hat r=\text{succ\_region}(l,r)$ for the region that representative belongs to. First, the request rate of a representative node aggregates the rates of the region it represents,
\begin{align}
\label{eq:add_cons_1}
 \lambda_{l-1,\hat r,\hat k}=\sum_{k}\lambda_{l,r,k}\, .
\end{align}
Second, functions that the upper level did not assign to the representative of the current region are placed elsewhere and must not be reconsidered locally. Since all inter-region communication passes through the head node, placing such a function virtually on the head node has the same effect as placing it outside the region. Collecting these functions in the set $\mathcal{M}_n$, that is, all $m$ with $P_{l-1,\hat r,n,m,\hat k}=0$, we impose
\begin{align}
\label{eq:add_cons_3}
 P_{l,r,n,m,0}=1\, \, \forall m\in \mathcal{M}_n\, .
\end{align}
Since these placements are virtual, they must not consume the memory of the head node, which is corrected in its utilization,
\begin{align}
\label{eq:add_cons_4}
	M_{l,r,0}=\frac{\sum_k \sum_n \sum_{m^\star} \lambda_{l,r,k} H_{l,r,k,n}P_{l,r,n,m^\star,0}R_{\text{func},m^\star,0}}{\text{RAM}_{\text{max},0}}\notag\\+M^0_{l,r,0}
\end{align}
with $m^\star\not\in\mathcal{M}_n$. If a complete deployment has been placed elsewhere, the number of deployments is reduced accordingly, which prunes regions without local placements.

Third, the selection variables have to be inherited. Because a representative node aggregates all users of its region, the cost of a subproblem can only be evaluated correctly if all requests of a region select the same deployment. 
Selection is therefore not recomputed below the top level. So, if $\hat k$ is a leaf node and $H_{l-1,\hat r,\hat k,n}=1$, then
\begin{align}
\label{eq:add_cons_5}
 H_{l,r,k,n}=1
\end{align}
must hold for all leaves $k$ of the subproblem.

Fourth, the head node also represents the requests reaching the region from other regions, which are routed through it, so it is treated as a leaf for those requests with
\begin{align}
\label{eq:add_cons_6}
	H_{l,r,0,n}&=\Gamma\Big(\sum_k H_{l-1,\hat r,k,n}\Big)\, ,\\
\label{eq:add_cons_2}
	\nu_{l,r}&=\sum_k\lambda_{0,0,k}-\lambda_{l-1,\hat r,\hat k}\, ,
\end{align}
where $\Gamma(\cdot)$ is the step function and indicates only whether deployment $n$ is relevant for the subproblem through external requests. The request volume is carried by the outside rate $\nu_{l,r}$ of~\eqref{eq:add_cons_2}. Here $\sum_k\lambda_{0,0,k}$ is the request rate of the whole architecture, which by~\eqref{eq:add_cons_1} is the same at every level and $\lambda_{l-1,\hat r,\hat k}$ is the demand originating in region $r$ itself. In the subproblem the head node is therefore treated as a leaf of rate $\lambda_{l,r,0}+\nu_{l,r}$, its own share plus the requests that reach the region from outside. Every region of every level $l\ge1$ has such a head node, except level $0$ as it is a single region.

The coupling~\eqref{eq:add_cons_5} reduces the degrees of freedom and typically increases the cost, since regional uniformity restricts the flexibility of users sharing a location or a provider. Decomposition therefore trades model accuracy for computational feasibility. With~\eqref{eq:add_cons_1}--\eqref{eq:add_cons_2}, problem~\eqref{eq:main} can be solved for every region of every level, requiring only communication down the levels and an update of node attributes after each placement.

\section{Stochastic selection and memory-aware placement}
\label{sec:improvements}
The following contributions address the loss of information and flexibility of the decomposition proposed in~\cite{adamek_large_scale}. The placement decides where the functions reside, but the cost that is finally incurred follows from the interaction of that placement with a stochastic stream of requests. Subsections~\ref{sub:policy} and~\ref{sub:policy_decomp} relax the selection policy so that this stream can be spread over several deployments even under the decomposition. Subsections~\ref{sub:eligibility} and~\ref{sub:capacity} ensure that the memory a placement requires is available where the relaxed policy sends the requests. Subsection~\ref{sub:full_problem} states the resulting problem.

\subsection{Stochastic routing probability}
\label{sub:policy}
The formulation of Section~\ref{sec:method} assumes a deterministic selection policy. The binary variable $H_{k,n}$ assigns all requests of leaf $k$ to one deployment. We relax it to
\begin{align}
\label{eq:relaxed_H}
	H_{k,n}\in[0,1]\, ,\qquad \sum_{n}H_{k,n}=1\quad\forall k\, ,
\end{align}
where $H_{k,n}$ is interpreted as the probability with which a request originating at leaf $k$ is routed to deployment $n$. During operation the orchestration layer draws the deployment of every incoming request from this distribution. The placement variables $P_{n,m,i}$ stay binary, so every deployment is still placed deterministically. Only the routing of a request becomes stochastic. The deterministic policy of \eqref{eq:det_H} is recovered for binary $H$, so the relaxation~\eqref{eq:relaxed_H} cannot increase the optimal value.
Every cost term of~\eqref{eq:main} is weighted by $\lambda_k H_{k,n}$ and summed over $k$ and $n$. Therefore, the objective terms $Z$ and $B$ remain the expected cost per request, now taken over the routing distribution.

The utilization cost encourages the distribution of requests over several deployments, as it penalizes the square of the aggregated rate routed to a deployment.
Thus, the relaxation~\eqref{eq:relaxed_H} can lead to a larger utilization of edge nodes. An inexpensive edge node that cannot host all requests of a user may host a part of them, which can be expressed by a fractional $H_{k,n}$.
Still, the selection strategy this represents is open-loop, as it implies no decision rule that reacts to the current utilization of a node. In Section~\ref{sub:recourse} the combination of the proposed placement strategy with such state-aware rules will be investigated.

\subsection{Decomposition under a stochastic policy}
\label{sub:policy_decomp}
Under the previously presented decomposition strategy~\cite{adamek_large_scale}, the subproblems inherit their selection through~\eqref{eq:add_cons_5} and~\eqref{eq:add_cons_6}. Constraint~\eqref{eq:add_cons_5} forces all users of a region onto the same deployment. This removes the flexibility the stochastic policy is meant to provide and has to be relaxed as well. 
In particular, only the demand the parent allocated to this region needs to be conserved by its own users.
The routing of the external demand is still fixed by users in other regions.
However, the head node $0$ of a region may carry its own users and, through~\eqref{eq:add_cons_2}, the outside rate $\nu_{l,r}$. Thus, one variable $H_{l,r,0,\cdot}$ cannot represent both streams.
We therefore separate the two streams on the head node and impose three conditions on every subproblem.

\subsubsection{Per-leaf simplex} For every leaf of the subproblem the selection is relaxed from binary to continuous variables
\begin{align}
\label{eq:new_cons_1}
	\sum_{n}H_{l,r,k,n}=1\, ,\quad H_{l,r,k,n}\in[0,1]\qquad\forall k\, .
\end{align}

\subsubsection{Demand conservation} We call a leaf of a subproblem a user leaf if requests physically originate there or in lower regions it represents. The own rate $\lambda^{\text{own}}_{l,r,k}$ of leaf $k$ is its request rate $\lambda_{l,r,k}$ if $k$ is a user leaf and zero otherwise, so that a head node contributes its own share (if present) alone and no longer the outside rate $\nu_{l,r}$. Replacing~\eqref{eq:add_cons_5}, we require
\begin{align}
\label{eq:new_cons_2}
	\sum_{k}\lambda^{\text{own}}_{l,r,k}H_{l,r,k,n}=\lambda^{\text{own}}_{l-1,\hat r,\hat k}\,H_{l-1,\hat r,\hat k,n}
\end{align}
for every deployment $n$. The users of a region may now route differently from one another. Together they conserve the demand that the upper level assigned to the region per deployment. Summing~\eqref{eq:new_cons_2} over $n$ and using~\eqref{eq:new_cons_1} shows that the two conditions are consistent and the existence of a feasible policy (every leaf copies the routing probability of the parent).

\subsubsection{External demand as a fixed pseudo-leaf} The external stream is not a degree of freedom of the subproblem, because users outside the region decide its routing. Analogous to $\lambda^{\text{own}}$ we describe it by the rate $\lambda^{\text{ext}}_{l,r,n}$ at which users outside region $r$ route to deployment $n$,
\begin{align}
\label{eq:new_cons_3}
	\lambda^{\text{ext}}_{l,r,n}=\sum_{k\neq\hat k}\lambda^{\text{own}}_{l-1,\hat r,k}H_{l-1,\hat r,k,n}+\lambda^{\text{ext}}_{l-1,\hat r,n}\, .
\end{align}
The first term collects the users of the parent region other than the representative of the current region, the second one is the external stream of the parent region itself. At $l=1$ the parent is the top-level problem and has no external stream.
Summing it over the deployments gives $\sum_n\lambda^{\text{ext}}_{l,r,n}=\nu_{l,r}$, so it resolves to the outside rate of~\eqref{eq:add_cons_2}.

In the subproblem the real leaves are weighted by $\lambda^{\text{own}}$ and each deployment receives one additional contribution weighted by the constant $\lambda^{\text{ext}}_{l,r,n}$, so that every such sum of the form $\sum_{k}\lambda_kH_{k,n}g_{n,k}$ is replaced by
\begin{align}
\label{eq:new_cons_4}
\sum_{k}\lambda^{\text{own}}_{l,r,k}H_{l,r,k,n}g_{n,k}+\lambda^{\text{ext}}_{l,r,n}g_{n,0}\, .
\end{align}
The rule applies to the monetary cost $Z$, to the basic time cost $B$, to both utilization terms and to the head-node correction~\eqref{eq:add_cons_4}. The external stream enters and leaves the region through the head node, so $g_{n,0}$ prices it with $L_{0,i}$ and $D_{m_{\text{end}},i,0}$ in place of the leaf-specific quantities.

A deployment has to remain represented in the subproblem as soon as a leaf of the region or the external stream routes to it with positive probability, because~\eqref{eq:new_cons_2} cannot be satisfied otherwise. However, the reduced pruning does not influence the overall computation time, as subproblems are executed in parallel on the individual head nodes of each region.

\subsection{Eligibility of a node for a function}
\label{sub:eligibility}
Let $\mathcal{L}(i)$ denote the set of physical devices represented by node $i$, so that $\mathcal{L}(i)=\{i\}$ at the last level and let $c_j$ be the memory capacity of device $j$. A region is represented by the aggregate of its devices, so the capacity attributed to node $i$ is the sum
	$\text{RAM}_{\text{max},i}=\sum_{j\in\mathcal{L}(i)}c_j=\lVert c\rVert_1\, .$
    
A function is executed on a single device. Any physical realization of a placement of function $m$ on node $i$ hosts $m$ on some $j\in\mathcal{L}(i)$ with $c_j\ge\text{RAM}_m$. With the largest hostable device of a node,
$\text{RAM}^{\text{node}}_i=\max_{j\in\mathcal{L}(i)}c_j ,$
we can therefore add the eligibility constraint
\begin{align}
\label{eq:eligibility}
	\text{RAM}_m P_{n,m,i}\leq\text{RAM}^{\text{node}}_i, \ \forall (n,m,i), m \notin \gM_n .
\end{align}
This condition is necessary for any realizable placement. It uses the maximum and not the sum, because memory cannot be pooled across devices to execute one function. Virtual placements allocated onto the head node by~\eqref{eq:add_cons_3} are exempt, since they are executed in another region and are not counted towards the memory of the head node.

Constraint~\eqref{eq:eligibility} is the counterpart of the relaxed selection policy. Routing only a part of the requests of a user to a deployment reduces the expected memory occupancy of the hosting device in proportion. However, the memory requirement is not reduced, because $\text{RAM}_m$ has to be available whenever the deployment is invoked. Without eligibility a relaxed policy can thus send requests to regions that are unable to serve them, so those requests are then queued infinitely.

\subsection{Level-consistent capacity for the utilization cost}
\label{sub:capacity}
The introduced eligibility constraint however does not influence how much memory of a node is occupied over different workflows. 
Overly utilized memory should be penalized by $w_3M_i^2$, which under decomposition has to be comparable across levels. 
However, consider for example the two-level architecture of Fig.~\ref{fig:example_decomposed}.
Level 0 optimizes $w_3M_i^2$ for sending an expected load $Q$ into region $1$ with $M_i=Q/\lVert c_{\gL(i)}\rVert_1$ according to~\eqref{eq:RAM_utilization_OG}. Level 1 distributes that load over the three devices of the region and optimizes $w_3\sum_{j\in\mathcal{L}(1)}M_j^2$ with $M_j=q_j/c_j$ and $\sum_j q_j=Q$, where $q_j$ is the share placed on device $j$. 
The upper-level penalty understates the lower-level penalty when the load can be distributed over multiple physical devices.
The following Proposition states a lower bound for the penalty of the lower level $w_3\sum_{j\in\mathcal{L}(1)}M_j^2$.

\begin{proposition}
\label{prop:l2}
The minimum of $\sum_{j\in\mathcal{L}(i)}(q_j/c_j)^2$ subject to $\sum_jq_j=Q$ and $q_j\ge0$ equals $Q^2/\lVert c\rVert_2^2$ and is attained at $q_j=Qc_j^2/\sum_{\tilde{j}}c_{\tilde{j}}^2$.
\end{proposition}
\begin{proof}
The Lagrangian is $\sum_j(q_j/c_j)^2-\mu(\sum_jq_j-Q)$ and stationarity gives $2q_j/c_j^2=\mu$. Substituting $q_j=\mu c_j^2/2$ into $\sum_jq_j=Q$ yields the stated allocation and evaluating the objective at it gives $Q^2/\lVert c_{\gL(i)}\rVert_2^2$. Convexity and $q_j\ge0$ being inactive at the stationary point certify minimality.
\end{proof}

Thus, for a region of $n_{\text{nodes}}$ identical devices of capacity $R$ the  penalty in the upper level is $Q^2/(n_{\text{nodes}}R)^2$, whereas the devices pay in the best case $Q^2/(n_{\text{nodes}}R^2)$, which is $n_{\text{nodes}}$ times more. The upper level therefore understates the utilization cost of a region by roughly the number of devices it contains, so the level that decides which region hosts a function is only slightly influenced by memory in contrast to the level that decides the physical placement.
Therefore, we propose to normalize the RAM demand of a region in the penalty term $M_i$ with $\lVert c_{\gL(i)}\rVert_2$: $M_i=Q/\lVert c_{\gL(i)}\rVert_2$.

Combining this with eligibility, the load of a function is normalized by the capacity that can actually host it. With
\begin{align}
\label{eq:capacity}
	\text{Cap}_i(x)=\big\lVert\{c_j: j\in\mathcal{L}(i),\ c_j\ge x\}\big\rVert_2\, ,
\end{align}
and~\eqref{eq:new_cons_4}, the node utilization of a subproblem reads
\begin{align}
\label{eq:node_util_new}
	M_{l,r,i}&=\sum_{n}\Big(\sum_{k}\lambda^{\text{own}}_{l,r,k}H_{l,r,k,n}+\lambda^{\text{ext}}_{l,r,n}\Big)\notag\\
	&\times\sum_{m^\star}\frac{P_{n,m^\star,i}R_{\text{func},m^\star,i}}{\text{Cap}_i(\text{RAM}_{m^\star})}+M^0_{i}\, ,
\end{align}
where, for the head node $i=0$, $m^\star$ runs over all eligible functions not in $\mathcal{M}_n$
, so that~\eqref{eq:node_util_new} also replaces~\eqref{eq:add_cons_4}. The division is applied per function, inside the sum. At the last level $\mathcal{L}(i)=\{i\}$ and $\text{Cap}_i(\text{RAM}_m)=c_i=\text{RAM}_{\text{max},i}$ for every function the node is eligible for. So, the physical level, on which the placement is finally realized, is unchanged.
However, Proposition~\ref{prop:l2} is exact only if every function can use every device of a region and if the load is assumed to be continuously spreadable. 
$M_{l,r,i}$ is then a sum of per-function pressures rather than the fraction of memory in use.
It still equals one when a single function saturates the node and coincides with the previous quantity at the physical level.

\subsection{Resulting optimization problem}
\label{sub:full_problem}
Collecting~\eqref{eq:relaxed_H},~\eqref{eq:eligibility} and~\eqref{eq:node_util_new}, the placement problem takes the form~\eqref{eq:main_new}, where the modifications with respect to~\eqref{eq:main} are highlighted. A subproblem of the decomposition replaces ~\eqref{eq:add_cons_5} and~\eqref{eq:add_cons_6} by~\eqref{eq:new_cons_1}--\eqref{eq:new_cons_3}, reweights every cost of~\eqref{eq:main_new} by~\eqref{eq:new_cons_4} and takes its node utilization from~\eqref{eq:node_util_new}, which also replaces~\eqref{eq:add_cons_4}. Constraints~\eqref{eq:add_cons_1},~\eqref{eq:add_cons_3} and~\eqref{eq:add_cons_2} remain unchanged.

\begin{figure*}
\begin{align}
\label{eq:main_new}
\begin{split}
\underset{P,T,H,S}{\operatorname{min}} \, &\underbrace{w_1\sum_{k}\sum_{n}\sum_{i}\lambda_k H_{k,n}\Big( P_{n,m_{\text{start}},i}D_{\text{in},i}+P_{n,m_{\text{end}},i}D_{m_{\text{end}},i,k}+\sum_{m}(P_{n,m,i}C_{m,i}+S_{n,m,i})\Big)}_{\text{Monetary costs }Z}\\
+&\underbrace{w_2\sum_{k}\sum_{n}\lambda_k H_{k,n}\left( T_{n}+\sum_{i}\left(P_{n,m_{\text{start}},i} L_{k,i}+P_{n,m_{\text{end}},i}L_{k,i}\right)\right)}_{\text{Basic Time cost }B}
+\underbrace{w_3\left(\sum_{n}\sum_{m}(u_{n,m})^2+\sum_{i}M_i^2\right)}_{\text{Utilization cost }U}
\end{split}\\
\begin{split} \notag
&\text{subject to:}\\
&\underbrace{\sum_{i} P_{n,m,i}=1 \,\,\forall (n,m)\quad \sum_{n} H_{k,n}=1\, ,\ \MoHe{H_{k,n}\in[0,1]} \,\,\forall (k)}_{\text{Placement and \MoHe{stochastic} selection constraint}} \quad\underbrace{S_{n,m,i}=\sum_{\tilde m}\sum_{j} P_{n,m,i}P_{n,\tilde m,j}a_{m,\tilde m} D_{m,i,j} \,\, \forall (n,m,i)}_{\text{Monetary bilinear variable}}\\
&\underbrace{T_n\geq\sum_{m}\sum_{i} (b_{c,m}P_{n,m,i}t_{m,i}+\sum_{\tilde m}\sum_{j} P_{n,m,i}P_{n,\tilde m,j}a_{m,\tilde m} b_{c,m} L_{i,j})\,\, \forall (n,c)}_{\text{Maximum branch time constraint}}\quad\underbrace{\MoHe{\text{RAM}_m P_{n,m,i}\leq\text{RAM}^{\text{node}}_i}}_{\MoHe{\text{Eligibility constraint}}}\\
 &\underbrace{M_i=\sum_k\sum_n\sum_m \frac{\lambda_k H_{k,n} P_{n,m,i}\,R_{\text{func},m,i}}{\MoHe{\text{Cap}_i(\text{RAM}_m)}}+M^0_{i}\, \forall (i)}_{\text{Node utilization, \MoHe{normalized by the eligible capacity}}}\quad \underbrace{u_{n,m}=\sum_k\sum_i \lambda_k H_{k,n} P_{n,m,i}t_{m,i}\, \forall (n,m)}_{\text{Function utilization}}
\end{split}
\end{align}
\vspace{-2ex}
\end{figure*}

Subsections~\ref{sub:scaling} and~\ref{sub:centralized} quantify the computational difference the proposed changes induce.

\section{Results and discussion}
\label{sec:results}

To judge the contributions shown in Section~\ref{sec:improvements}, we investigate the performance, scalability and optimality gap on a case study. Furthermore, we consider the combination with state-aware selection rules and the application on historic traces.
The case study consists of a simulated architecture with two levels and four regions of 10 nodes each, which gives $40$ physical devices of which 20 are user leaves. We consider two cloud providers and two regions of edge devices. Cloud nodes incur monetary cost but offer more memory and execute a function faster. Computation on edge nodes is not priced but limited in memory. Table~\ref{tab:setup} lists the simulated parameters of workflows and serverless nodes, all of which are either fixed or drawn uniformly from the stated interval. Modeling parameters are chosen in the order of magnitude reported for real deployments~\cite{GHORBIAN2024103291}.
The edge RAM budget listed in Table~\ref{tab:setup} and the edge request rate belong to a level-$0$ user node and are split randomly over the devices of its region.

\begin{table}[tbp]
\centering
\caption{Parameters of the case study. Intervals denote uniform distributions. $\rho_{\text{data}}$ is the probability that a function has a dependency.}
\label{tab:setup}
\footnotesize
\setlength{\tabcolsep}{3pt}
\begin{tabular}{@{}>{\raggedright\arraybackslash}p{0.26\columnwidth}>{\raggedright\arraybackslash}p{0.25\columnwidth}@{\hspace{4pt}}>{\raggedright\arraybackslash}p{0.18\columnwidth}>{\raggedright\arraybackslash}p{0.22\columnwidth}@{}}
\hline
Architecture&Value&Workflow&Value\\
\hline
$n_l$&$2$&Workflows&$10$\\
Nodes per region&$10$&$n_{\text{deployments}}$&$[2,\,5]$\\
Physical devices&$40$ ($20$ leaves)&$n_{\text{func}}$&$[3,\,7]$\\
$p_{\text{RAM}}$&$\{0.0167,\,0.02\}$&$\text{RAM}_m$&$[10,\,100]\,$\SI{}{MB}\\
$p_{\text{send}}$&$\{0.01,\,0.001\}$&$t_{\text{func},m}$&$[10,\,30]\,$s\\
$p_{\text{data}}$&$\{0.01,\,0.005\}$&$x_{m,i}$ (cloud)&$[0.6,\,0.8]$\\
Edge RAM budget&$[100,\,1000]\,$\SI{}{MB}&$d_{\text{in}}$&$[0,\,100]\,$\SI{}{MB}\\
$L_{i,j}$ (level $0$)&$[0,\,1]\,$s&$d_{\text{send}}$&$[10,\,100]\,$\SI{}{MB}\\
Latency decrease&$10$ per level&$d_{\text{data}}$&$[0,\,100]\,$\SI{}{MB}\\
Edge request rate&$[0.03,\,0.05]\,\mathrm{s}^{-1}$&$\rho_{\text{data}}$&$0.2$\\
\multicolumn{1}{@{}l}{Weights $w_1$, $w_2$}&\multicolumn{1}{l}{$0.5$, $0.5$} &\multicolumn{1}{@{}l}{Horizon $t_{\text{sim}}$}&\multicolumn{1}{l}{$\SI{400}{s}$, 10 times}\\
\hline
\end{tabular}
\end{table}

Requests are drawn from a Poisson process with the rate $\lambda_k$ as in~\cite{hoseinyfarahabady_model_2018}.
Each request draws its deployment from $H_{k,\cdot}$ and runs its functions on the nodes they were placed on. Requests are served first-in, first-out under two blocking rules. A deployed function serves one request at a time and no function starts on a node whose memory is exhausted. Blocked requests wait, so the realized cost is
$C=w_1Z+w_2\left(B+W\right),$
with the waiting time $W$ in place of the heuristic utilization cost $U$ of the placement problem. All subproblems are solved to proven optimality with Gurobi~\cite{gurobi} on an Intel i9 24-core processor. Every configuration is simulated ten times on different request streams over a horizon of $t_{\text{sim}}=\SI{400}{s}$ each. 
The code is openly available\footnote{\url{github.com/MoritzHein/SSMaDObWPSC}}.

\subsection{Stochastic selection policy and the memory capacity model}
\label{sub:policy_results}
\begin{figure}
	\centering
	\includegraphics[width=0.49\textwidth]{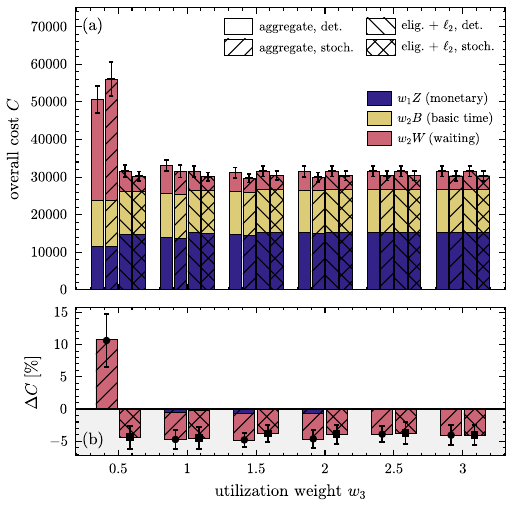}
	\caption{Panel (a) shows the simulated cost of both policies for the aggregate capacity model and for eligibility with the $\ell_2$ capacity against the utilization weight $w_3$. Bars stack the contributions $w_1Z$, $w_2B$ and $w_2W$ of the realized cost. Markers in (a) and (b) show the $95\,\%$ confidence intervals. Panel (b) shows the cost difference between the deterministic (det.) and stochastic (stoch.) models for the aggregate capacity model (diagonal hatching) and for eligibility with the $\ell_2$ capacity (cross diagonal hatching). 
    }\vspace{-2ex}
	\label{fig:results}
\end{figure}

We compare $24$ configurations, resulting from the combination of the two memory capacity models (the aggregate capacity of~\eqref{eq:main} and eligibility with the capacity of~\eqref{eq:capacity}), the two selection policies (stochastic and deterministic) with six utilization weights $w_3$ from 0.5 to 3. 
Figure~\ref{fig:results} reports the simulated cost of all 24 configurations. Comparing deterministic against stochastic selection policy, in eleven of the twelve comparisons the stochastic policy is cheaper by up to $5\%$. 

The difference consists almost entirely of waiting time, which drops by around $20\%$. This is expected, because the stochastic policy allows a more flexible selection to reduce blocking.

The single exception is the aggregate capacity model at $w_3=0.5$. With a small utilization weight and an aggregate capacity the upper level barely penalizes memory and assigns functions to regions whose devices cannot host them. The overloading of edge nodes leads to substantially larger waiting times, especially for the stochastic selection.
Eligibility together with the capacity~\eqref{eq:capacity} removes this regime and the waiting time is at a similar level for all $w_3$. The lowest cost over all investigated values with the aggregated capacity only differs by $1\%$ from the lowest value under the proposed eligibility and the capacity~\eqref{eq:capacity}. Thus, the memory model contributes robustness at negligible cost. 

\subsection{Scaling to larger architectures}
\label{sub:scaling}
The contributions to reduce the waiting time should not impede the scalability of the decomposition. 
Therefore, we compare the deterministic with the stochastic selection policy on architectures with two to four levels.
The utilization weight is fixed at $w_3=1$, the eligibility model is used throughout with the other parameters stated in Table~\ref{tab:setup}. The RAM budget of level 0 nodes is adapted such that the budget at the lowest level is comparable across architectures.

Following~\cite{adamek_large_scale} we report the computation time of the decomposed placement as $	t_c=\sum_{l=0}^{n_l-1}\underset{r}{\operatorname{max}}\, t_{c,r,l}$ ,
summed over all workflows, because the subproblems of one level are independent and can be solved in parallel. Every subproblem covers one region of ten nodes, so the effort per subproblem is bounded and only their number grows. Table~\ref{tab:scaling} reports the computation time together with the simulated cost.

\begin{table}[tbp]
\centering
\caption{Decomposed placement on architectures with 2-4 levels, $w_3=1$ with the eligibility model. $t_c$ is the parallel solution time summed over the ten workflows, $C$ the simulated overall cost and $\Delta$ the paired relative difference between the deterministic and the stochastic policy.}
\label{tab:scaling}
\footnotesize
\setlength{\tabcolsep}{3.5pt}
\begin{tabular}{rrrrrrr}
\hline
&&\multicolumn{2}{c}{$t_c$ [s]}&\multicolumn{2}{c}{$C$}&\\
\cline{3-4} \cline{5-6}
$n_l$&devices&det.&stoch.&det.&stoch.&$\Delta$ [\%]\\
\hline
$2$&$40$&$0.95$&$1.26$&$31468$&$30066$&$-4.5$\\
$3$&$400$&$1.07$&$12.49$&$29870$&$28378$&$-5.0$\\
$4$&$4000$&$1.19$&$17.99$&$27767$&$25137$&$-9.5$\\
\hline
\end{tabular}
\end{table}

Table~\ref{tab:scaling} shows that the performance benefit of the stochastic selection policy persists and even increases for larger architectures. However, the solution time increases compared to the deterministic placement as the selection is not fixed in the subproblems and these are thus harder to solve.

\subsection{Comparison with the centralized solution}
\label{sub:centralized}
To quantify the accuracy loss due to the decomposition we solve the centralized problem on the whole architecture and compare it against the decomposed placement. The comparison is possible only on small architectures. For this particular case, we investigate architectures of two levels with four regions in the top level and two to five nodes in each region. On these architectures we compare the decomposed with the centralized solution under the two capacity models with the two selection policies and fixed $w_3=1$.

\begin{table}[tbp]
\centering
\caption{Comparison between decomposed ($\mathrm{dec}$) and centralized ($\mathrm{cen}$), different memory models at $w_3=1$. $C_{\mathrm{dec}}$ and $C_{\mathrm{cen}}$ are the mean simulated overall costs, $g$ their gap and $t_{\mathrm{dec}}$, $t_{\mathrm{cen}}$ the solution times. The asterisk marks solver termination after 1 hour with an optimality gap of $0.04\%$.}
\label{tab:central}
\footnotesize
\setlength{\tabcolsep}{3.5pt}
\begin{tabular}{rllrrrrr}
\hline
dev.&model&pol.&$C_{\text{dec}}$&$C_{\text{cen}}$&$g$ [\%]&$t_{\text{dec}}$ [s]&$t_{\text{cen}}$ [s]\\
\hline
$8$&aggr.&det.&$30310$&$28302$&$+6.6$&$1.1$&$7$\\
&aggr.&stoch.&$29391$&$28580$&$+2.8$&$1.6$&$28$\\
&elig., $\ell_2$&det.&$29689$&$28302$&$+4.7$&$1.0$&$6$\\
&elig., $\ell_2$&stoch.&$28265$&$28479$&$-0.8$&$1.5$&$28$\\
\hline
$12$&aggr.&det.&$32259$&$29593$&$+8.3$&$1.1$&$38$\\
&aggr.&stoch.&$32548$&$29215$&$+10.2$&$1.6$&$162$\\
&elig., $\ell_2$&det.&$30559$&$29593$&$+3.2$&$1.1$&$24$\\
&elig., $\ell_2$&stoch.&$28746$&$29006$&$-0.9$&$1.7$&$107$\\
\hline
$16$&aggr.&det.&$34053$&$30253$&$+11.2$&$1.1$&$227$\\
&aggr.&stoch.&$32289$&$30214$&$+6.4$&$1.6$&$497$\\
&elig., $\ell_2$&det.&$31356$&$30253$&$+3.5$&$1.0$&$163$\\
&elig., $\ell_2$&stoch.&$30201$&$30327$&$-0.4$&$1.4$&$349$\\
\hline
$20$&aggr.&det.&$32284$&$29222$&$+9.5$&$1.1$&$1318$\\
&aggr.&stoch.&$32591$&$29377$&$+9.9$&$1.6$&$1247$\\
&elig., $\ell_2$&det.&$30698$&$29235$&$+4.8$&$1.1$&$572$\\
&elig., $\ell_2$&stoch.&$29356$&$29417$&$-0.2$&$1.5$&$3786^*$ \\
\hline
\end{tabular}
\end{table}

Table~\ref{tab:central} reports the two solution times, the simulated cost of both solutions and their gap
	$g=(C_{\text{dec}}-C_{\text{cen}})/C_{\text{dec}}$.
With model~\eqref{eq:main} of~\cite{adamek_large_scale} the cost of the decomposed placement is up to $11.2\%$ larger than the centralized one. Under the combined extensions proposed in Section~\ref{sec:improvements} the gap vanishes. Thus, our contributions remove most of the accuracy loss caused by the decomposition.
A small negative gap is possible as the utilization cost is only a heuristic for the waiting time.

The centralized solution time grows with the number of nodes, from seconds at eight nodes up to an hour at 20 nodes, while the decomposed solution stays at a few seconds. 
Using the stochastic policy in this case study leads to an increase in solution time, especially for the centralized approach. 
\subsection{Investigation of selection policies} \label{sub:recourse}
Until now, the results were created under the selection fixed by the optimization problem. However, both the stochastic and the deterministic policies lack recourse, meaning they ignore the current utilization of a node when a deployment is selected, leading to avoidable blocking.
To investigate the effect of recourse, we combine the placements of Subsection~\ref{sub:policy_results} with state-aware selection rules and compare them to the previous \emph{open-loop} policies. The  selection rules are:
1.) \emph{free-sample} - Sample according to $H$, but only over all free deployments (not possible for deterministic).
2.) \emph{least loaded} - Choose uniformly between free deployments. If all are blocked, take deployment with least waiting time.
\begin{figure}
    \centering
    \includegraphics[width=0.49\textwidth]{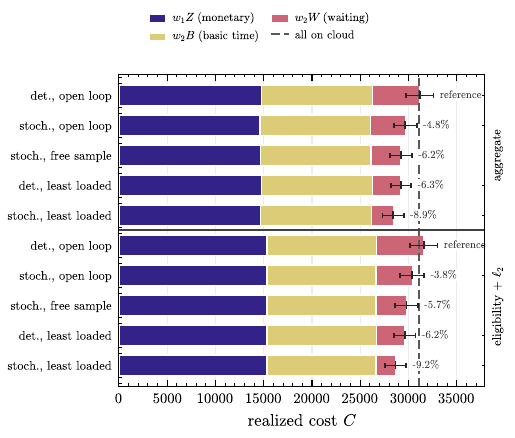}
    \caption{Mean realized cost under different selection policies for the placements under the deterministic (det.) and the stochastic (stoch.) selection variable $H$ for $w_3=1.5$ with $95\%$ confidence intervals. The cost is decomposed into money cost $w_1Z$, basic time cost $w_2B$ and waiting time cost $w_2W$. The mean cost of the all-on-cloud heuristic is shown as a vertical line. The mean cost for the edge-first heuristic, $53353$, is out of scale and not shown.} \vspace{-2ex}
    \label{fig:policies}
\end{figure}
Additionally, we compare the costs against two heuristic placements, investigating the edge cases of putting all deployments on the cloud or as much on edge nodes as eligible~\cite{xie_workflow_2023}.
Other heuristic-based schemes~\cite{DEHURY2024111179} approach the serverless placement problem with different objectives and assumptions. Therefore, they are not directly comparable to the setting considered in this work.
Figure~\ref{fig:policies} shows the cost reduction under state-aware selection policies compared to the open-loop application of the determined selection of the optimization problem. With the exception of the deterministic open-loop placement problem, all policies beat the all-on-cloud heuristic on average. Utilizing recourse leads to a cost reduction in all cases. Restricting the selection policy to only the placements considered in the optimization problem is less beneficial than considering all available placements in the ``least loaded" policy. However, combining the placement with the stochastic relaxation of $H$ and the ``least loaded" policy leads to the lowest cost.
\subsection{Real-world applicability} \label{sub:trace}
\begin{figure}
    \centering
    \includegraphics[width=0.99\linewidth]{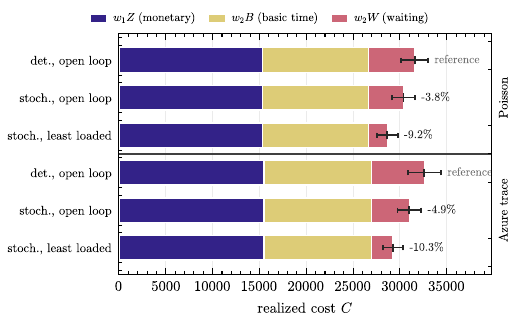}
    \caption{Mean cost and paired difference to the deterministic policy with the eligibility constraint and the $\ell_2$ capacity, $w_3=1.5$ with $95\%$ confidence intervals. The cost is decomposed into money cost $w_1Z$, basic time cost $w_2B$ and waiting time cost $w_2W$. Request rates are either sampled from a Poisson distribution or adapted from the trace of the Azure dataset~\cite{shahradServerlessWildCharacterizing2020}.}
    \label{fig:trace}
\end{figure}

To investigate real-world applicability of the presented approaches, we adapt the Azure functions trace~\cite{shahradServerlessWildCharacterizing2020} to a time-varying request rate and simulate them on the same placements as in the previous sections (see Table~\ref{tab:setup}).
Figure~\ref{fig:trace} shows a slight increase in cost for the Azure trace with higher variability.  However, also the advantages of the proposed contributions slightly increase, even more so with the state-aware selection rule.
This shows that, even under varying request rate, the placement still performs reasonable and the contributions hold their merit.

\section{Conclusion}
\label{sec:conclusion}
Optimization-based workflow placement in serverless edge-fog-cloud networks typically suffers from combinatorial complexity. 
We propose two extensions to a model-based method~\cite{adamek_large_scale} that tackles the growth of complexity by a decentralized decomposition. First, relaxing the selection variable to a routing probability increases flexibility in the selection of a deployment.
Under decomposition a demand conservation constraint replaces regional uniformity, which keeps the per-user flexibility of the centralized problem. 
Second, an eligibility constraint forbids placements that no device of a region could host and the capacity that normalizes the utilization cost becomes the Euclidean norm of the eligible capacities, which gives a lower bound on the utilization penalty at the next lower level. This conveys structural information which was previously lost by the decomposition.

In simulated case studies the stochastic policy reduces the overall cost by up to $5\%$. The waiting time caused by resource blocking is reduced by about $20\%$, while the monetary cost and the basic time cost are unchanged. The memory capacity model removes the regime in which the relaxation is harmful and together the two extensions close the gap to the centralized solution in the simulation. Replacing the fixed selection strategy with state-aware heuristics further decreases waiting time, especially under the proposed changes. Future work will consider state-aware policies in the placement problem.

\section*{Acknowledgement}
This work has been funded by the Deutsche Forschungsgemeinschaft (DFG, German Research Foundation) - Project number 495343202. 
We acknowledge the use of generative AI tools (\url{claude.ai}) for the prototyping of code and linguistic aid over all sections. After using this tool, the authors reviewed and edited the content as needed and take full responsibility for the content of the publication.

\bibliographystyle{IEEEtran}
\bibliography{dfg_minlp_placement.squeezed}

@article{MOAKHAR2024103890,
	title = {An Efficient Mechanism for Function Scheduling and Placement in Function as a Service Edge Environment},
	author = {Moakhar, Sahar Pilevar and Abrishami, Saeid},
	journal = {J. Netw. Comput. Appl.},
	volume = {226},
	number = {C},
	issn = {1084-8045},
	year = {2024}
}

@article{luo2024efficient,
	title = {Efficient and flexible component placement for serverless computing},
	author = {Luo, Shouxi and Li, Ke and Xing, Huanlai and Fan, Pingzhi},
	journal = {IEEE Syst. J.},
	volume = {18},
	number = {2},
	year = {2024},
	publisher = {IEEE}
}

@article{neptune,
	author = {Baresi, Luciano and Hu, Davide Yi Xian and Quattrocchi, Giovanni and Terracciano, Luca},
	title = {NEPTUNE: A Comprehensive Framework for Managing Serverless Functions at the Edge},
	year = {2024},
	issue_date = {March 2024},
	publisher = {Assoc. for Comput. Machinery},
	address = {New York, NY, USA},
	volume = {19},
	number = {1},
	journal = {ACM Trans. Auton. Adapt. Syst.}
}

@inproceedings{costless,
	author = {Elgamal, Tarek and Sandur, Atul and Nahrstedt, Klara and Agha, Gul},
	booktitle = {2018 IEEE/ACM Symp. Edge Comput. (SEC)},
	title = {Costless: Optimizing Cost of Serverless Computing through Function Fusion and Placement},
	year = {2018},
	volume = {},
	number = {}
}

@article{DEHURY2024111179,
	title = {Def-DReL: Towards a sustainable serverless functions deployment strategy for fog-cloud environments using deep reinforcement learning},
	journal = {Appl. Soft Comput.},
	volume = {152},
	year = {2024},
	author = {Chinmaya Kumar Dehury and Shivananda Poojara and Satish Narayana Srirama}
}

@article{xu2023stateful,
	title = {Stateful serverless application placement in MEC with function and state dependencies},
	author = {Xu, Zichuan and Zhou, Lizhen and Liang, Weifa and Xia, Qiufen and Xu, Wenzheng and Ren, Wenhao and Ren, Haozhe and Zhou, Pan},
	journal = {IEEE Trans. Comput.},
	volume = {72},
	number = {9},
	year = {2023},
	publisher = {IEEE}
}

@article{raza2023configuration,
	title = {Configuration and placement of serverless applications using statistical learning},
	author = {Raza, Ali and Akhtar, Nabeel and Isahagian, Vatche and Matta, Ibrahim and Huang, Lei},
	journal = {IEEE Trans. Netw. Service Manage.},
	volume = {20},
	number = {2},
	year = {2023},
	publisher = {IEEE}
}

@article{GHORBIAN2024103291,
	title = {Function Placement Approaches in Serverless Computing: A Survey},
	journal = {J. Syst. Archit.},
	volume = {157},
	year = {2024},
	author = {Mohsen Ghorbian and Mostafa Ghobaei-Arani and Rohollah Asadolahpour-Karimi}
}

@inproceedings{alarbi2024eco,
	title = {ECO: edge continuum orchestrator framework for managing serverless chains across the cloud{-}edge spectrum},
	author = {Alarbi, Muhamed and Belson, Robert and Lutfiyya, Hanan},
	booktitle = {2024 33rd Int. Conf. Comput. Commun. Networks (ICCCN)},
	year = {2024}
}

@inproceedings{mahgoub2021sonic,
	title = {SONIC: Application-aware data passing for chained serverless applications},
	author = {Mahgoub, Ashraf and Shankar, Karthick and Mitra, Subrata and Klimovic, Ana and Chaterji, Somali and Bagchi, Saurabh},
	booktitle = {2021 USENIX Annu. Tech. Conf.},
	year = {2021}
}

@misc{gurobi,
	author = {{Gurobi Optimization, LLC}},
	title = {{Gurobi Optimizer Reference Manual}},
	year = {2024},
	url = {https://www.gurobi.com}
}

@article{wang2024briskchain,
	title = {BriskChain: Decentralized function composition for high-performance serverless computing},
	author = {Wang, Kan and Ma, Jing and Lai, Edmund M-K},
	journal = {IEEE Access},
	volume = {12},
	year = {2024}
}

@article{jia,
	author = {Jia, Yunshan and Jin, Chao and Li, Qing and Liu, Xuanzhe and Jin, Xin},
	journal = {IEEE Trans. Netw.},
	title = {FaaSPR: Latency-Oriented Placement and Routing Optimization for Serverless Workflow Processing},
	year = {2025},
	volume = {33},
	number = {4}
}

@article{wang,
	author = {Wang, Zhijie and Zhang, Zhen and He, Tengjiao and Xie, Hao},
	journal = {IEEE Trans. Netw. Service Manage.},
	title = {LPCD: A Parallel Candidate Deployment Strategy in Stateful Serverless Computing With Low Latency},
	year = {2025},
	volume = {22},
	number = {6}
}

@inproceedings{majewski,
	author = {Majewski, Marcin and Pawlik, Maciej and Malawski, Maciej},
	booktitle = {2021 IEEE/ACM 21st Int. Symp. Cluster, Cloud Internet Comput. (CCGrid)},
	title = {Algorithms for scheduling scientific workflows on serverless architecture},
	year = {2021},
	volume = {},
	number = {}
}

@article{xie_workflow_2023,
	title = {Workflow {Scheduling} in {Serverless} {Edge} {Computing} for the {Industrial} {Internet} of {Things}: {A} {Learning} {Approach}},
	volume = {19},
	copyright = {https://ieeexplore.ieee.org/Xplorehelp/downloads/license-information/IEEE.html},
	shorttitle = {Workflow {Scheduling} in {Serverless} {Edge} {Computing} for the {Industrial} {Internet} of {Things}},
	number = {7},
	journal = {IEEE Trans. Ind. Inform.},
	author = {Xie, Renchao and Gu, Dier and Tang, Qinqin and Huang, Tao and Yu, Fei Richard},
	year = {2023}
}

@article{eismann_state_2022,
	title = {The {State} of {Serverless} {Applications}: {Collection}, {Characterization}, and {Community} {Consensus}},
	volume = {48},
	copyright = {https://ieeexplore.ieee.org/Xplorehelp/downloads/license-information/IEEE.html},
	shorttitle = {The {State} of {Serverless} {Applications}},
	number = {10},
	journal = {IEEE Trans. Softw. Eng.},
	author = {Eismann, Simon and Scheuner, Joel and Eyk, Erwin Van and Schwinger, Maximilian and Grohmann, Johannes and Herbst, Nikolas and Abad, Cristina L. and Iosup, Alexandru},
	year = {2022}
}

@inproceedings{sahraei_xfaas_2023,
	address = {Koblenz, Germany},
	title = {{XFaaS}: {Hyperscale} and {Low} {Cost} {Serverless} {Functions} at {Meta}},
	shorttitle = {XFaaS},
	booktitle = {Proc. 29th {Symposium} {Operating} {Systems} {Principles}},
	author = {Sahraei, Alireza and Demetriou, Soteris and Sobhgol, Amirali and Zhang, Haoran and Nagaraja, Abhigna and Pathak, Neeraj and Joshi, Girish and Souza, Carla and Huang, Bo and Cook, Wyatt and Golovei, Andrii and Venkat, Pradeep and Mcfague, Andrew and Skarlatos, Dimitrios and Patel, Vipul and Thind, Ravinder and Gonzalez, Ernesto and Jin, Yun and Tang, Chunqiang},
	year = {2023}
}

@article{hoseinyfarahabady_model_2018,
	title = {A {Model} {Predictive} {Controller} for {Managing} {QoS} {Enforcements} and {Microarchitecture}{-}{Level} {Interferences} in a {Lambda} {Platform}},
	volume = {29},
	copyright = {https://ieeexplore.ieee.org/Xplorehelp/downloads/license-information/IEEE.html},
	number = {7},
	journal = {IEEE Trans. Parallel Distrib. Syst.},
	author = {HoseinyFarahabady, M. Reza and Zomaya, Albert Y. and Tari, Zahir},
	year = {2018}
}

@article{zahed2025efficient,
	title = {An efficient function placement approach in serverless edge computing},
	author = {Zahed, Atiya and Ghobaei-Arani, Mostafa and Esmaeili, Leila},
	journal = {Comput.},
	volume = {107},
	number = {3},
	year = {2025},
	publisher = {Springer}
}

@article{rajan_review_2020,
	title = {A review on serverless architectures - function as a service ({FaaS}) in cloud computing},
	volume = {18},
	number = {1},
	journal = {TELKOMNIKA (Telecommunication Comput. Electronics Control)},
	author = {Rajan, Arokia Paul},
	year = {2020}
}

@incollection{yilmaz_multivocal_2020,
	title = {A {Multivocal} {Literature} {Review} of {Function}-as-a-{Service} ({FaaS}) {Infrastructures} and {Implications} for {Software} {Developers}},
	booktitle = {Systems, {Software} {Services} {Process} {Improvement}},
	author = {Yilmaz, Murat and Niemann, Jörg and Clarke, Paul and Messnarz, Richard},
	year = {2020}
}

@article{schultz_twostage_1996,
	title = {Two‐stage stochastic integer programming: a survey},
	volume = {50},
	shorttitle = {Two‐stage stochastic integer Program.},
	number = {3},
	journal = {Statistica Neerlandica},
	author = {Schultz, R. and Stougie, L. and Van Der Vlerk, M. H.},
	year = {1996}
}

@article{marler_weighted_2010,
	title = {The weighted sum method for multi-objective optimization: new insights},
	volume = {41},
	copyright = {http://www.springer.com/tdm},
	shorttitle = {The weighted sum method for multi-objective Optim.},
	number = {6},
	journal = {Structural Multidisciplinary Optim.},
	author = {Marler, R. Timothy and Arora, Jasbir S.},
	year = {2010}
}

@article{adamek_large_scale,
	  author={Adamek, Joshua and Carl, Natalie and Schirmer, Trever and Heinlein, Moritz and Bermbach, David and Lucia, Sergio},
  journal={IEEE Access}, 
  title={Large-Scale Workflow Placement in Serverless Computing Using Integer Nonlinear Programming}, 
  year={2026},
  volume={14},
  number={},
  pages={134707-134721},
  doi={10.1109/ACCESS.2026.3728586}}

@inproceedings{shahradServerlessWildCharacterizing2020,
	title = {Serverless in the {{Wild}}: {{Characterizing}} and {{Optimizing}} the {{Serverless Workload}} at a {{Large Cloud Provider}}},
	shorttitle = {Serverless in the {{Wild}}},
	booktitle = {2020 {{USENIX Annu. Tech. Conference}}},
	author = {Shahrad, Mohammad and Fonseca, Rodrigo and Goiri, Inigo and Chaudhry, Gohar and Batum, Paul and Cooke, Jason and Laureano, Eduardo and Tresness, Colby and Russinovich, Mark and Bianchini, Ricardo},
	year = {2020},
	isbn = {978-1-939133-14-4},
	langid = {english}
}

\end{document}